\documentclass[sigconf,natbib=false]{acmart}
\AtBeginDocument{%
  }

\usepackage{acronym}
\usepackage{adjustbox}
\usepackage{multirow}
\usepackage{cite}
\usepackage{subcaption}
\usepackage{xcolor}
\usepackage{balance}
\usepackage{eso-pic}

\copyrightyear{2027}
\acmYear{2027}
\acmDOI{XXXXXXX.XXXXXXX}
\acmConference[SAC'27]{The 42nd ACM/SIGAPP Symposium on Applied Computing}{April 5--9, 2027}{Gwangju, South Korea}
\acmISBN{979-X-XXXX-XXXX-X/27/04}

\begin{document}

\title{When Detection Windows Matter: Adversarial Robustness Against Network Intrusions}


 \author{Michael Kevin Ntako Koungni}
 \affiliation{%
   \institution{Fondazione Bruno Kessler \and
University of Trento}
   \city{Trento}
   \country{Italy} 
 }
\email{michael.ntako@unitn.it}

 \author{Domenico Siracusa}
 \affiliation{
   \institution{University of Trento}
   \city{Trento}
   \country{Italy}
}
\email{domenico.siracusa@unitn.it}

 \author{Roberto Doriguzzi-Corin}
 \affiliation{
   \institution{Fondazione Bruno Kessler}
   \city{Trento}
   \country{Italy}
 }
 \email{rdoriguzzi@fbk.eu}







\acrodef{ML}{Machine Learning}
\acrodef{AML}{Adversarial Machine Learning}
\acrodef{IDS}{Intrusion Detection System}
\acrodef{NIDS}{Network Intrusion Detection System}

\acrodef{PGD}{Projected Gradient Descent}
\acrodef{FGSM}{Fast Gradient Sign Method}
\acrodef{CW}[C\&W]{Carlini \& Wagner Attack}
\acrodef{JSMA}{Jacobian-based Saliency Map Attack}
\acrodef{BIM}{Basic Iterative Method}

\acrodef{AJSMA}{Adaptive Jacobian-based Saliency Map Attack}
\acrodef{MoEvA2}{Multiobjective Evolutionary Adversarial Attack}
\acrodef{CPGD}{Constrained Projected Gradient Descent}
\acrodef{CAPGD}{Constrained Adaptive Projected Gradient Descent}
\acrodef{CCW}[C-C\&W]{Constrained Carlini \& Wagner Attack}

\acrodef{ZOO}{Zeroth-Order Optimization}

\acrodef{CPAD}{Constraint-Projected Adversarial Attack}

\acrodef{MLP}{Multi-Layer Perceptron}
\acrodef{CNN}{Convolutional Neural Network}
\acrodef{RNN}{Recurrent Neural Network}
\acrodef{LSTM}{Long Short-Term Memory}
\acrodef{DNN}{Deep Neural Network}

\acrodef{LR}{Logistic Regression}
\acrodef{DT}{Decision Tree}
\acrodef{RF}{Random Forest}
\acrodef{GB}{Gradient Boosting}
\acrodef{BN}{Bayesian Network}

\acrodef{DoS}{Denial of Service}
\acrodef{DDoS}{Distributed Denial of Service}

\acrodef{SHAP}{SHapley Additive exPlanations}
\acrodef{DDoS}{Distributed Denial of Service}
\acrodef{DoS}{Denial of Service}

\acrodef{WGAN}{Wasserstein Generative Adversarial Network}
\acrodef{BFS}{Basic Feature Sequence}
\acrodef{MTU}{Maximum Transmission Unit}

\acrodef{FNR}{False Negative Rate}
\acrodef{G-FNR}{Global False Negative Rate}

\begin{abstract}
Time-window-based detection is a practical approach to deploying \acf{ML}-based \acp{NIDS} in real-world networks, enabling timely detection decisions based on continuously observed traffic rather than requiring complete traffic flows. However, since each decision relies only on the traffic observed within a limited time interval, the \ac{NIDS} operates with a partial view of the underlying network communication, raising important challenges for assessing its robustness against adversarial attacks. The detection window determines how much traffic information is available to the \ac{NIDS} when making a decision, and its duration typically involves a trade-off between detection performance and detection delay. However, how detection window length affects adversarial robustness remains largely unexplored.

In this paper, we assess the robustness of time-window-based \acp{NIDS} against realistic problem-space adversarial perturbations, including packet delay, jitter, packet loss, packet corruption, and packet duplication. Experiments on eight different network attacks show that shorter detection windows generally offer greater resilience to adversarial perturbations. We demonstrate that adversarial training substantially improves resilience, reducing the evasion rate by more than 50\%. These results highlight the importance of detection window length and training configuration in designing resilient time-window-based \acp{NIDS}.
\end{abstract}


\maketitle

\AddToShipoutPictureFG*{%
    \AtPageUpperLeft{%
        \put(\LenToUnit{1.5cm},\LenToUnit{-1cm}){%
            \parbox{\dimexpr\paperwidth-3cm\relax}{%
                \centering\footnotesize
                This is the author's version of an article
                that has been accepted for publication in the
                42nd ACM/SIGAPP Symposium on Applied Computing (SAC'27).
            }%
        }%
    }%
}
\section{Introduction}


Time-window-based \acf{ML}-\acp{NIDS} enable real-time detection of malicious traffic by collecting and analysing network traffic over successive time intervals \cite{zhou2024real,lucid}, allowing attacks to be detected and mitigated before the underlying communication ends. However, this online detection process introduces specific challenges for adversarial robustness, in addition to those affecting \ac{ML}-based \acp{NIDS} in general \cite{enna,he,Alhussien2024Constraining}. In particular, the effectiveness of adversarial perturbations depends on the information available to the \ac{NIDS} at each detection step.

Many works in the literature assume that the \ac{ML}-\ac{NIDS} has access to the entire network flow and makes a single detection decision after the communication ends \cite{alotaibi2023,fence,cpgd,novel,cpad}. Under this assumption, adversarial perturbations are designed to evade a single decision based on the complete flow, resulting in a threat model that is not completely realistic. In this regard, many modern \acp{NIDS} \cite{lucid, zhou2024real, raskovalov2024nids} perform online detection by collecting network traffic over consecutive time windows and analysing the collected packets at the end of each window. Since each decision is based only on the packets observed within a limited time interval, the \ac{NIDS} has access to partial information about the flow rather than its complete representation. Furthermore, multiple detection decisions are made throughout the lifetime of the flow.
In this more realistic setting, an attacker must craft an attack that evades detection in every time window containing packets belonging to the malicious flow to ensure that the communication remains undetected throughout its entire lifetime. Achieving robustness against such attacks is more challenging because the attacker might leverage the partial information available to the \ac{NIDS} at each detection step. Consequently, the detection window length becomes an important factor influencing both detection performance and resilience to adversarial attacks. Despite its importance, this aspect has received little attention in the adversarial machine learning literature.


In this paper, we investigate the robustness of time window-based \ac{ML}-\acp{NIDS} against realistic problem-space adversarial attacks, focusing on how the detection time window and its configuration during training and testing influence the ability to detect malicious traffic. The underlying intuition is that the time window determines how network traffic is grouped and presented to the detector; consequently, changing its length may affect how adversarial perturbations influence the extracted traffic representation and, ultimately, the detection outcome. Configuring the time window during training exposes the model to partial flow representations similar to those observed at runtime, but may also limit its adaptability to changes in detection window length that become necessary as security requirements evolve.

To investigate these effects, we consider three configurations: \textit{one-to-one}, where training and testing use the same window length; \textit{one-to-all}, where a model trained with a single window length is tested with different lengths; and \textit{all-to-all}, where training and testing use multiple window lengths. This comparison assesses the impact of window length on adversarial robustness and whether training with multiple lengths improves generalization across configurations. We evaluate these configurations against the realistic network-level adversarial attacks proposed in \cite{CatilloTowards}, which introduce packet delay, jitter, loss, corruption, and duplication rather than directly modifying feature vectors.

To effectively evaluate the robustness of time window-based \acp{NIDS}, traditional metrics such as the false negative rate (FNR) are insufficient because they assess each detection window independently, while the same flow may appear in different windows. To address this limitation, we introduce the \emph{Global False Negative Rate (G-FNR)}, which considers an attack successful only if the malicious flow remains undetected throughout its entire lifetime.  We also investigated the use of adversarial training to improve the robustness of the detector and study how its effectiveness changes with the detection time-window length.

The proposed study is conducted using a state-of-the-art network intrusion detection \ac{ML} model called LUCID \cite{lucid} and eight attacks from the CICIDS2017 dataset \cite{cic17}. The experimental results show that the detection time-window length has a significant impact on adversarial robustness. In general, shorter detection windows provide greater robustness, because they contain fewer perturbed packets and give the detector more opportunities to identify a malicious flow before the communication ends. As expected, static time-window configurations, in which the \ac{ML}-\ac{NIDS} is trained and tested using the same window length, generally achieve better results than dynamic configurations. This is likely because matching window lengths ensure consistent traffic representations, while training with multiple window lengths provides some benefits, but does not improve robustness across all testing windows, particularly for longer windows. The results also show that adversarial training improves the robustness of the detector, reducing the G-FNR to very low values across all evaluated time-window lengths.

\begin{figure*}[t!]
    \centering
    \includegraphics[width=1\linewidth]{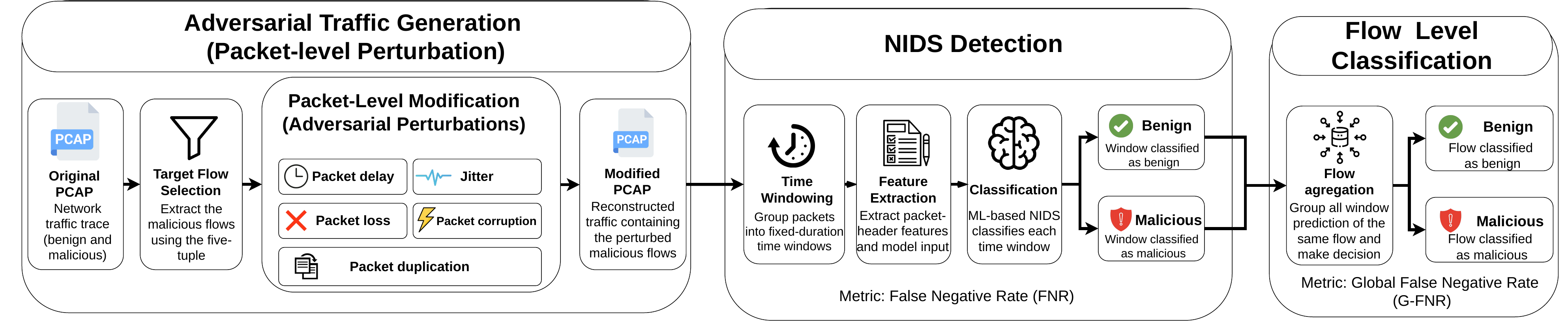}
    \caption{Overview of the methodology for packet-level adversarial perturbation and flow-level NIDS classification.}
    \label{fig:pipeline}
\end{figure*}



\section{Related Work}
\label{sec:related}

Several studies have shown that \ac{ML}-based \acp{NIDS} are vulnerable to adversarial attacks, where malicious traffic is modified to evade detection \cite{han2020evaluating,He2023Adversarial,tiki}. Early works mainly considered feature-space attacks, where perturbations are applied directly to the features used by the detection model. Although useful for identifying model vulnerabilities, these attacks may produce feature vectors that cannot be reproduced in real network traffic. Constraint-aware attacks improve the realism of these examples by restricting perturbations according to feature mutability, valid ranges, dependencies, and preservation of malicious functionality \cite{Alhussien2024Constraining, cpgd, cpad}. However, satisfying constraints at the feature level does not necessarily guarantee that the resulting adversarial sample can be generated in the network.

More recent studies have focused on problem-space attacks, where perturbations are applied directly to packets or network traffic. Han et al. \cite{han2020evaluating} showed that functionality-preserving traffic modifications can significantly reduce the detection performance of \acp{NIDS}. Sharon et al. \cite{SharonTANTRA} demonstrated that modifying packet timing without changing packet contents can lead to successful evasion, while Debicha et al. \cite{Debicha2023Adv-Bot} generated realistic adversarial botnet traffic while preserving its malicious behavior. Catillo et al. \cite{CatilloTowards} used traffic shaping to apply realistic perturbations directly to network traffic. Other approaches, including Deep PackGen \cite{HoreDeep}, ProGen\cite{WangProGen}, and PATG\cite{YaoModeling}, also generate adversarial examples at the packet or traffic level while considering traffic validity and attack functionality. These studies confirm that realistic changes to traffic characteristics can affect NIDS decisions, but their evaluations mainly consider individual samples or complete flows.

Different defense mechanisms have been proposed to improve the robustness of \ac{ML}-based \acp{NIDS} \cite{apollon,tiki}. Adversarial training is one of the most common approaches and consists of including adversarial samples during training so that the model learns to correctly classify perturbed traffic \cite{tiki}. Other approaches focus on reducing the dependence of the detector on features that can easily be controlled by an attacker. For example, perturbability-aware feature selection considers how difficult a feature is to manipulate in practice when selecting the information used by the detector \cite{elShehaby2024A}. Ensemble-based approaches have also been investigated to improve robustness by combining decisions from different models. These defenses mainly focus on improving the model or the features used for classification, while the traffic is temporally organized before classification has received less attention from an adversarial robustness perspective.

The temporal organization of network traffic may also influence the robustness of a detector. Time window-based \ac{NIDS} analyze traffic over successive intervals and can therefore make several detection decisions during the lifetime of the same flow \cite{dromard2017online,raskovalov2024nids}. LUCID  \cite{lucid}, for example, analyzes packet-level information collected from flows within fixed time windows. The window length determines the observation period available to construct each detection sample. Short windows can provide faster decisions but may contain limited information about an ongoing flow, while longer windows provide a broader view of the traffic. Previous studies have mainly investigated window configurations in terms of detection performance, detection delay, and computational cost \cite{lucid,Liu2025A}. Sliding and adaptive window approaches have also been explored to better handle changes in network traffic \cite{santos2023reinforcement}. However, these temporal strategies have not primarily been studied from the perspective of robustness against adversarial traffic.

Although realistic adversarial attacks and different defense mechanisms have been widely investigated, the robustness of time window-based \ac{ML}-\acp{NIDS} under adversarial conditions remains to the best of our knowledge not explored. Existing problem-space attacks show that packet timing, packet length, and other traffic characteristics can be manipulated to evade detection, but they do not systematically consider whether the adversarial traffic remains undetected across successive detection windows. In a time window-based system, a malicious flow can be classified multiple times during its lifetime; therefore, evading one window does not necessarily result in successful flow-level evasion. Moreover, while the window length is known to affect conventional detection performance, its influence on adversarial robustness remains unclear. This work investigates these aspects by evaluating realistic adversarial traffic across successive detection windows and analysing how the time-window length influences the robustness of a time window-based \ac{ML}-\ac{NIDS}.
\section{Threat Model}
\label{sec:threat_model}

\subsection{Attacker knowledge}

We assume a black-box scenario in which the attacker has no knowledge of the internal architecture, parameters, or feature representation of the target \ac{NIDS}. In particular, the attacker does not have access to the learning algorithm, feature extraction process, model weights, training data, or decision boundaries. However, the attacker knows that the \ac{NIDS} performs flow classification over fixed time windows, but does not know their duration. 

\subsection{Attacker goals}

The attacker's objective is to ensure that a malicious flow is classified as benign in every detection window in which it appears, while preserving the functionality of the original attack. 
Considering

\begin{equation}
    \mathbf{y}=\{y_1,y_2,\ldots,y_K\}, \label{goal1}
\end{equation}

where $y_k\in\{0,1\}$ denotes the prediction of the \ac{NIDS} for the malicious flow in the $k$-th detection window, with $0$ representing benign and $1$ representing malicious. The attacker's objective is to generate a perturbed traffic trace such that

\begin{equation}
    y_k = 0,\qquad \forall k\in\{1,\ldots,K\}, \label{goal}
\end{equation}

where $K$ is the total number of detection windows in which the malicious flow is observed. Unlike traditional adversarial attacks against \ac{NIDS}, which assume that the detector classifies a flow only after observing its complete traffic and therefore generate perturbations on the feature representation of the entire flow, our attacker targets \ac{NIDS} that performs detection on partial flow representations over consecutive time windows. Consequently, the attacker seeks to remain undetected throughout the entire lifetime of the malicious flow. 

\subsection{Attacker capabilities}

We assume that the attacker controls the device that generates the malicious traffic and can modify how the traffic is transmitted before it enters the network. Specifically, the attacker can modify only the attack traffic by introducing packet delay, jitter, packet loss, packet duplication, and packet corruption before the traffic enters the network. These perturbations are applied while preserving the original attack behavior, ensuring that the malicious activity remains functional after the perturbation. However, the attacker cannot modify the \ac{NIDS}, access its internal operation, or interfere with legitimate network traffic. 



\section{Methodology}
\label{sec:metho}
This section describes the methodology adopted to evaluate the robustness of time window-based \ac{ML}-\ac{NIDS} against realistic packet-level adversarial perturbations. As illustrated in Figure~\ref{fig:pipeline}, the proposed approach consists of three main stages: adversarial traffic generation through packet-level perturbations, \ac{NIDS} detection through time windowing, feature extraction, and classification, and flow-level aggregation to determine the final classification of each flow. The following subsections describe each stage in detail.

\subsection{Flow extraction}

The first step of our framework is to extract the target network flows from the input PCAP file. In computer networks, a flow represents a sequence of packets exchanged between two communication endpoints. Flows are commonly identified using the standard five-tuple, which uniquely describes a communication by its source IP address, destination IP address, source port, destination port, and transport protocol. Packets sharing the same five-tuple belong to the same flow, which can be represented as:
\begin{equation}
F = (Id, P),
\end{equation}

where \(Id\) is the flow identifier defined as
\begin{equation}
Id = (\mathrm{IP}_s,\mathrm{Port}_s,\mathrm{IP}_d,\mathrm{Port}_d,\mathrm{Proto}),
\end{equation}

and \(P\) is the ordered sequence of packets belonging to the flow,
\begin{equation}
P = \{p_1,p_2,\ldots,p_N\}, \label{pack}
\end{equation}

where \(N\) denotes the total number of packets in the flow.

Each packet be represented represented as:
\begin{equation}
p_i=(t_i,l_i,\mathbf{c}_i),
\end{equation}

where \(t_i\) is the packet timestamp \(l_i\) is the packet length in bytes, and \(\mathbf{c}_i\) is the content. The packets are ordered according to their timestamps such that $t_1 < t_2 < \cdots < t_N.$

For each input PCAP file, our framework extracts all flows whose source and destination IP addresses match the attacker-defined target IP addresses. Each extracted flow is then processed independently during the traffic perturbation stage. Processing each flow separately ensures that the temporal modifications applied to one flow do not affect the timing of the other flows.

\subsection{Time window-based detection}

Time window-based \ac{ML}-\ac{NIDS} continuously monitor network traffic and perform detection during the lifetime of a flow. To enable real-time detection, the incoming traffic is divided into consecutive time windows of fixed duration \(T\). Each active flow is analyzed independently within every detection window, allowing the ML-NIDS to identify malicious activities before the flow terminates.

Taking \(t_1\) as the timestamp of the first packet observed by the ML-NIDS. The \(k\)-th detection window is defined as:
\begin{equation}
W_k=\left[t_1+(k-1)T,\;t_1+kT\right),
\end{equation}

where $k\in\{1,\ldots,K\}$ (see Equation \eqref{goal}).

For a flow \(F\), the set of packets that arrive during the \(k\)-th detection window is
\begin{equation}
P_k=\left\{p_i \in P \mid t_i \in W_k\right\},
\end{equation}

where \(P\) is the ordered sequence of packets belonging to the flow.

To satisfy the computational constraints of online traffic analysis, the ML-NIDS analyzes at most the first \(n\) packets of each flow within every detection window. Therefore, the packet set used for feature extraction is defined as
\begin{equation}
\hat{P}_k=
\begin{cases}
P_k, & \text{if  } |P_k| \leq n,\\
\mathrm{first}_n(P_k), & \text{if  }|P_k| > n,
\end{cases}
\end{equation}

where \(\mathrm{first}_n(P_k)\) denotes the first \(n\) packets of \(P_k\) ordered according to their timestamps.

The selected packets are then transformed into a feature vector
\begin{equation}
\mathbf{x}_k=\phi(\hat{P}_k),
\end{equation}

where \(\phi(\cdot)\) represents the feature extraction process. Finally, the feature vector is classified by the ML-NIDS $f(\cdot)$ according to
\begin{equation}
y_k=f(\mathbf{x}_k),
\end{equation}

where \(y_k \in \{0,1\}\), with \(0\) indicating benign traffic and \(1\) indicating malicious traffic. As a result, a flow that spans multiple detection windows generates a sequence of predictions, one for each detection window in which the flow is observed.

\subsection{Adversarial traffic generation}

To evaluate the robustness of the considered time window-based \ac{ML}-\ac{NIDS}, adversarial traffic is generated by applying realistic network perturbations directly to the original PCAP files. Rather than modifying extracted features, the proposed framework perturbs packet-level characteristics that can be controlled by an attacker or result from network conditions, while preserving the malicious functionality of the original traffic. After evaluating several state-of-the-art attacks, the perturbation profile used in our experiments is derived from the traffic control (\texttt{tc}) configuration proposed in \cite{CatilloTowards} and combines packet delay, jitter, packet loss, corruption, and duplication. The adversarial traffic is generated by applying the following perturbations.

\begin{itemize}

\item \textbf{Packet delay and jitter.}
Each packet first experiences a fixed propagation delay \(D\). An additional variable delay (jitter) is then added to emulate the natural variation of network latency. This additional delay introduced is modeled as a non-negative Gaussian random variable,
\begin{equation}
J_i=\max(0,Z_i)
\qquad \text{with }
Z_i \sim \mathcal{N}(0,\sigma^2),
\end{equation}

where \(\sigma\) controls the magnitude of the timing variation. The use of the \(\max(\cdot)\) operator ensures that negative delays are not generated. The final transmission timestamp of the packet is then given by
\begin{equation}
t_i'=t_i+D+J_i.
\end{equation}

\item \textbf{Packet loss.}
Each packet is independently discarded with probability \(P_{\mathrm{loss}}\). Formally,
\begin{equation}
p_i=
\begin{cases}
\emptyset, & \text{with probability } P_{\mathrm{loss}},\\
p_i, & \text{otherwise}.
\end{cases}
\end{equation}

This perturbation reduces the number of packets observed by the intrusion detection system.

\item \textbf{Packet corruption.}
Each packet is corrupted with probability \(P_{\mathrm{corr}}\). When selected, a small number of randomly chosen bits in the packet payload are flipped while preserving the packet headers. The corrupted payload is expressed as
\begin{equation}
\mathbf{c}_i'= \mathbf{c}_i \oplus \mathbf{e},
\end{equation}

where \(\oplus\) denotes the bitwise XOR operation and \(\mathbf{e}\) is a sparse binary vector indicating the flipped bit positions.

\item \textbf{Packet duplication.}
Each packet is duplicated with probability \(P_{\mathrm{dup}}\). The duplicated packet is identical to the original packet but is transmitted shortly after it. Its transmission timestamp is
\begin{equation}
t_i^{\mathrm{dup}}= t_i'+\delta,
\end{equation}

with $\delta$ a uniformly distributed delay that ensures the duplicated packet arrives shortly after the original one.

\end{itemize}

At the end of this process, the perturbed packets are sorted according to their timestamps before being written to the output PCAP file. This guarantees that the generated capture remains temporally consistent after applying the different timing perturbations.

\subsection{Global False Negative Rate computation}

Traditional \acf{FNR} measures the proportion of malicious samples classified as benign. However, this metric does not fully describe the robustness of a time window-based \ac{ML}-\ac{NIDS}, since the same malicious flow may be analyzed several times during its lifetime. A flow may evade detection in one window but be detected in a later window. In this case, the flow should not be considered as having completely evaded the detector.

To capture this behavior, we introduce the \emph{Global False Negative Rate} (G-FNR). This metric considers a malicious flow as an evading flow only when it is classified as benign in every detection window in which it appears.

Considering $\mathcal{F}=\{F_1,F_2,\ldots,F_M\}$ as the set of $M$ malicious flows. For each flow $F_j$, let $K_j$ be the number of detection windows in which the flow is active, with $y_{j,k}\in\{0,1\}$ the prediction for flow $F_j$ in its $k$-th detection window, the complete evasion indicator of flow $F_j$ is defined as
\begin{equation}
e_j = \prod_{k=1}^{K_j} \left(1-y_{j,k}\right).
\end{equation}

The value of $e_j$ is equal to $1$ only when the flow is classified as benign in all its detection windows. If the flow is detected in at least one window, then $e_j=0$.

The Global False Negative Rate is then computed as
\begin{equation}
\mathrm{G\text{-}FNR} = \frac{1}{M}\sum_{j=1}^{M} e_j = \frac{1}{M}\sum_{j=1}^{M}\prod_{k=1}^{K_j}\left(1-y_{j,k}\right).
\end{equation}

A G-FNR of $0$ means that every malicious flow was detected in at least one of its detection windows. In contrast, a G-FNR of $1$ means that all malicious flows remained undetected throughout their entire lifetime. Therefore, a lower G-FNR indicates greater robustness against adversarial traffic, while a higher G-FNR indicates that more malicious flows successfully evade detection across all windows.

\section{Experiment Setup}
\label{sec:ExperSet}

\subsection{Dataset}

We evaluate the proposed attack using eight representative attacks from the CICIDS2017 dataset. The selected attacks include FTP Patator, SSH Patator, Brute Force, XSS, DoS GoldenEye, DoS Hulk, DoS Slowhttptest, and DoS Slowloris. These attacks represent different types of network threats commonly used to evaluate intrusion detection systems.

FTP Patator and SSH Patator are brute-force attacks that repeatedly try different username and password combinations to gain unauthorized access to FTP and SSH servers. Brute Force is a web attack that attempts to guess the login credentials of a web application, while XSS (Cross-Site Scripting) injects malicious scripts into web pages to compromise users visiting the application.

The remaining attacks are \ac{DoS} attacks. \ac{DoS} Hulk floods the web server with a large number of HTTP requests, while \ac{DoS} GoldenEye opens many HTTP connections to overload the server. In contrast, \ac{DoS} Slowhttptest and \ac{DoS} Slowloris are low-rate \ac{DoS} attacks that send HTTP requests very slowly, keeping connections open for a long time and preventing the server from handling legitimate user requests.

\begin{figure}[!t]
    \centering
    \includegraphics[width=0.9\columnwidth]{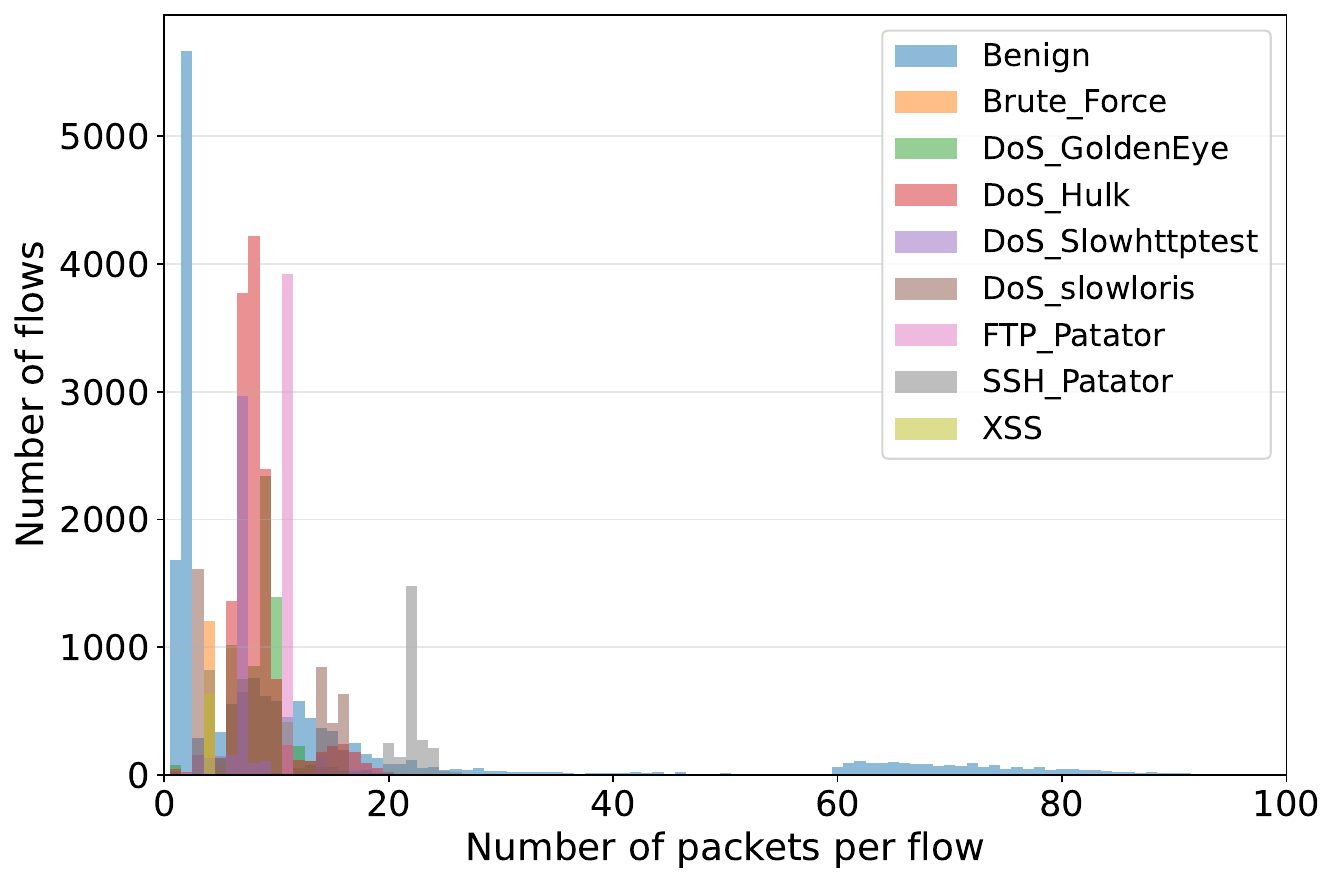}
    \caption{Distribution of the number of packets per flow.} 
    \label{fig:attStat}
    \vspace{-4mm}
\end{figure}

For each attack, malicious flows are extracted from the original PCAP files using the five-tuple identifier. Figure \ref{fig:attStat} shows the distribution of the number of packets per completed flow. The distribution shows that the majority of attack flows contain fewer than 100 packets, although a small number of flows contain more. These statistics provide useful information on the packet distribution of each attack type and guide the selection of training parameters for \ac{ML}-\ac{NIDS}.


\begin{table*}[!t]
\centering
\caption{LUCID \ac{G-FNR} before and after perturbation for various values of $t$.}
\label{tab:lucid_gfnr}
\begin{adjustbox}{max width=\textwidth}
\renewcommand{\arraystretch}{1.0}
\setlength{\tabcolsep}{2pt}
\begin{tabular}{lr|ccc|ccc|ccc|ccc|ccc|ccc}
\toprule
\multirow{3}{*}{Attack} &
\multirow{3}{*}{Number of Flow} &
\multicolumn{18}{c}{Detection windows length (second)}\\
\cmidrule(lr){3-20}
&
&
\multicolumn{3}{c|}{1} &
\multicolumn{3}{c|}{3} &
\multicolumn{3}{c|}{5} &
\multicolumn{3}{c|}{10} &
\multicolumn{3}{c|}{20} &
\multicolumn{3}{c}{100}\\
\cmidrule(lr){3-5}
\cmidrule(lr){6-8}
\cmidrule(lr){9-11}
\cmidrule(lr){12-14}
\cmidrule(lr){15-17}
\cmidrule(lr){16-20}
&
&
Before & After & Delta &
Before & After & Delta &
Before & After & Delta &
Before & After & Delta &
Before & After & Delta &
Before & After & Delta\\
\midrule

FTP Patator &
3958 &
2.34\% & 56.48\% & \textbf{54.14\%} &
0.28\% & 61.77\% & \textbf{61.49\%} &
0.28\% & 73.75\% & \textbf{73.47\%} &
0.28\% & 74.70\% & \textbf{74.42\%} &
0.00\% & 75.19\% & \textbf{75.19\%} &
0.00\% & 76.20\% & \textbf{76.20\%} \\

SSH Patator &
2464 &
5.80\% & 56.67\% & \textbf{50.87\%} &
7.19\% & 63.60\% & \textbf{56.41\%} &
0.00\% & 68.79\% & \textbf{68.79\%} &
0.00\% & 71.30\% & \textbf{71.30\%} &
0.00\% & 73.13\% & \textbf{73.13\%} &
0.00\% & 74.39\% & \textbf{74.39\%} \\

Brute Force &
1349 &
1.33\% & 4.32\% & \textbf{2.99\%} &
0.07\% & 11.71\% & \textbf{11.64\%} &
0.00\% & 47.74\% & \textbf{47.74\%} &
0.00\% & 46.62\% & \textbf{46.62\%} &
0.00\% & 47.46\% & \textbf{47.46\%} &
0.00\% & 42.99\% & \textbf{42.99\%} \\

XSS &
661 &
1.21\% & 4.67\% & \textbf{3.46\%} &
0.45\% & 9.24\% & \textbf{8.79\%} &
0.15\% & 50.07\% & \textbf{49.92\%} &
0.15\% & 49.47\% & \textbf{49.32\%} &
0.00\% & 50.53\% & \textbf{50.53\%} &
0.00\% & 45.69\% & \textbf{45.69\%} \\

DoS GoldenEye &
7574 &
0.00\% & 1.73\% & \textbf{1.73\%} &
0.28\% & 18.20\% & \textbf{17.92\%} &
5.26\% & 30.87\% & \textbf{25.61\%} &
4.59\% & 40.58\% & \textbf{35.99\%} &
0.90\% & 47.79\% & \textbf{46.89\%} &
0.20\% & 55.98\% & \textbf{55.78\%} \\

DoS Hulk &
14072 &
0.00\% & 19.40\% & \textbf{19.40\%} &
0.00\% & 37.00\% & \textbf{37.00\%} &
0.00\% & 37.06\% & \textbf{37.06\%} &
0.00\% & 60.23\% & \textbf{60.23\%} &
0.00\% & 56.82\% & \textbf{56.82\%} &
0.00\% & 52.74\% & \textbf{52.74\%} \\

DoS Slowhttptest &
4213 &
1.28\% & 5.00\% & \textbf{3.72\%} &
3.85\% & 9.24\% & \textbf{5.39\%} &
2.42\% & 15.43\% & \textbf{13.01\%} &
1.88\% & 41.40\% & \textbf{39.52\%} &
1.16\% & 38.10\% & \textbf{36.94\%} &
9.96\% & 36.98\% & \textbf{27.02\%} \\

DoS slowloris &
3860 &
0.64\% & 3.62\% & \textbf{2.98\%} &
4.39\% & 14.75\% & \textbf{10.36\%} &
4.87\% & 19.30\% & \textbf{14.43\%} &
6.26\% & 36.84\% & \textbf{30.58\%} &
0.00\% & 34.22\% & \textbf{34.22\%} &
7.20\% & 35.57\% & \textbf{28.37\%} \\

\midrule

Average &
&
1.58\% & 18.99\% & \textbf{17.41\%} &
2.06\% & 28.19\% & \textbf{26.13\%} &
1.62\% & 42.88\% & \textbf{41.25\%} &
1.65\% & 52.64\% & \textbf{51.00\%} &
0.26\% & 52.91\% & \textbf{52.65\%} &
2.17\% & 52.57\% & \textbf{50.40\%} \\

Weighted average &
&
0.89\% & 18.17\% & \textbf{17.28\%} &
1.43\% & 30.86\% & \textbf{29.43\%} &
1.84\% & 38.10\% & \textbf{36.27\%} &
1.78\% & 53.43\% & \textbf{51.65\%} &
0.31\% & 53.19\% & \textbf{52.89\%} &
1.87\% & 53.27\% & \textbf{51.40\%} \\

\bottomrule
\end{tabular}
\end{adjustbox}
\end{table*}

\subsection{Intrusion detection system configuration}

The experiments were conducted using the LUCID \cite{lucid} intrusion detection system, a CNN-based model designed for online network traffic analysis. LUCID continuously monitors network traffic by dividing each flow into fixed time windows and independently classifying each window as benign or malicious.

Each input sample corresponds to a single network flow observed during a time window of \(t\) seconds and contains a maximum of \(n\) packets. For every packet, LUCID extracts 11 header features, namely the relative packet arrival time, packet length, highest protocol layer, IP flags, protocol identifiers, TCP segment length, TCP acknowledgment number, TCP flags, TCP window size, UDP length, and ICMP type. If a flow contains fewer than \(n\) packets within a time window, the remaining positions are filled with zero-padding to produce a fixed-size input suitable for the CNN. Conversely, if more than \(n\) packets are observed within the same time window, only the first \(n\) packets, ordered by their arrival time, are retained and the remaining packets are discarded. 

Following the original LUCID configuration and based on the attack packets per flow distribution reported in Figure \ref{fig:attStat}, the number of packets per sample was fixed to \(n=100\), ensuring that the model processes almost all packets observed within a detection time window. To investigate the effect of the detection time-window length on the robustness of the LUCID \ac{NIDS}, we consider six different detection window lengths (\(t \in \{1, 3, 5, 10, 20, 100\}\) seconds), and three different training and testing configurations: \textit{one-to-one}, \textit{one-to-all}, and \textit{all-to-all}.In all configurations, the training, validation, and test sets are generated following the original LUCID data-processing methodology \cite{lucid}. The same LUCID architecture and input representation are maintained across all configurations, while the time-window lengths used for training and testing are varied.

\begin{itemize}
    \item \textbf{One-to-one.} In this configuration, LUCID is trained and tested using the same time-window length. For each evaluated window length, a separate model is trained using each window length and then evaluated using the same length. For example, a model trained using a 10 seconds window is tested only with 10 second windows. This configuration allows us to evaluate the robustness of \ac{ML}-\ac{NIDS} when the training and testing conditions are consistent.

    \item \textbf{One-to-all.} In this configuration, LUCID is trained using a single selected time-window length and then tested using multiple window lengths. We trained the model using a 10 seconds window and tested using 1, 3, 5, 10, 20 and 100 second windows. This configuration evaluates how the detector behaves when the time-window length used during testing differs from the one used during training.

    \item \textbf{All-to-all.} In this configuration, LUCID is trained using data generated with a set of different time-window lengths and then tested using the same set of window lengths. In this case the training data was generated using 1, 3, 5, 10, 20 and 100 second windows, and the resulting model is then evaluated separately using each of these window lengths. This configuration evaluates whether training with multiple time-window lengths can improve the robustness of the detector across different testing conditions.
\end{itemize}


\subsection{Adversarial traffic generation}

The adversarial traffic used throughout the experiments is generated by applying the perturbations described in Section~\ref{sec:metho}. The objective is to evaluate the robustness of the considered time-window-based \ac{ML}-\ac{NIDS} against realistic packet-level perturbations while preserving the original malicious functionality of each attack.

The perturbation process combines latency, jitter, packet loss, packet corruption, and packet duplication. In our experiments, latency is set to $20$ms and jitter to $25$ms, while packet loss, packet corruption, and packet duplication are set to $5\%$, $5\%$, and $2\%$, respectively. These perturbation settings correspond to the configuration adopted by Catillo et al. \cite{CatilloTowards}.

Packet corruption is not applied to the \textit{FTP Patator}, \textit{SSH Patator}, \textit{Brute Force}, and \textit{XSS} attacks, as corrupting packet payloads may affect the functionality of these attacks.

\subsection{Adversarial Training}

To evaluate whether adversarial training improves the robustness of the studied \ac{ML}-\ac{NIDS}, additional models are trained using both the original and adversarial traffic. For each attack, adversarial samples are generated using the perturbation framework described in Section \ref{sec:metho} and merged with the original malicious traffic to form an augmented training set. Benign traffic remains unchanged during the training process.

The adversarial samples are generated using the same perturbation parameters employed during the robustness evaluation. The trained model is then evaluated on both the original and perturbed test traffic to assess its ability to generalize to previously unseen adversarial perturbations. The robustness improvement is quantified using both the conventional \ac{FNR} and the proposed G-FNR.

\section{Experiment results}
\label{sec:experRes}

\begin{figure*}[!t]
    \centering
    \begin{minipage}[t]{0.49\textwidth}
        \centering
        \includegraphics[width=\linewidth]{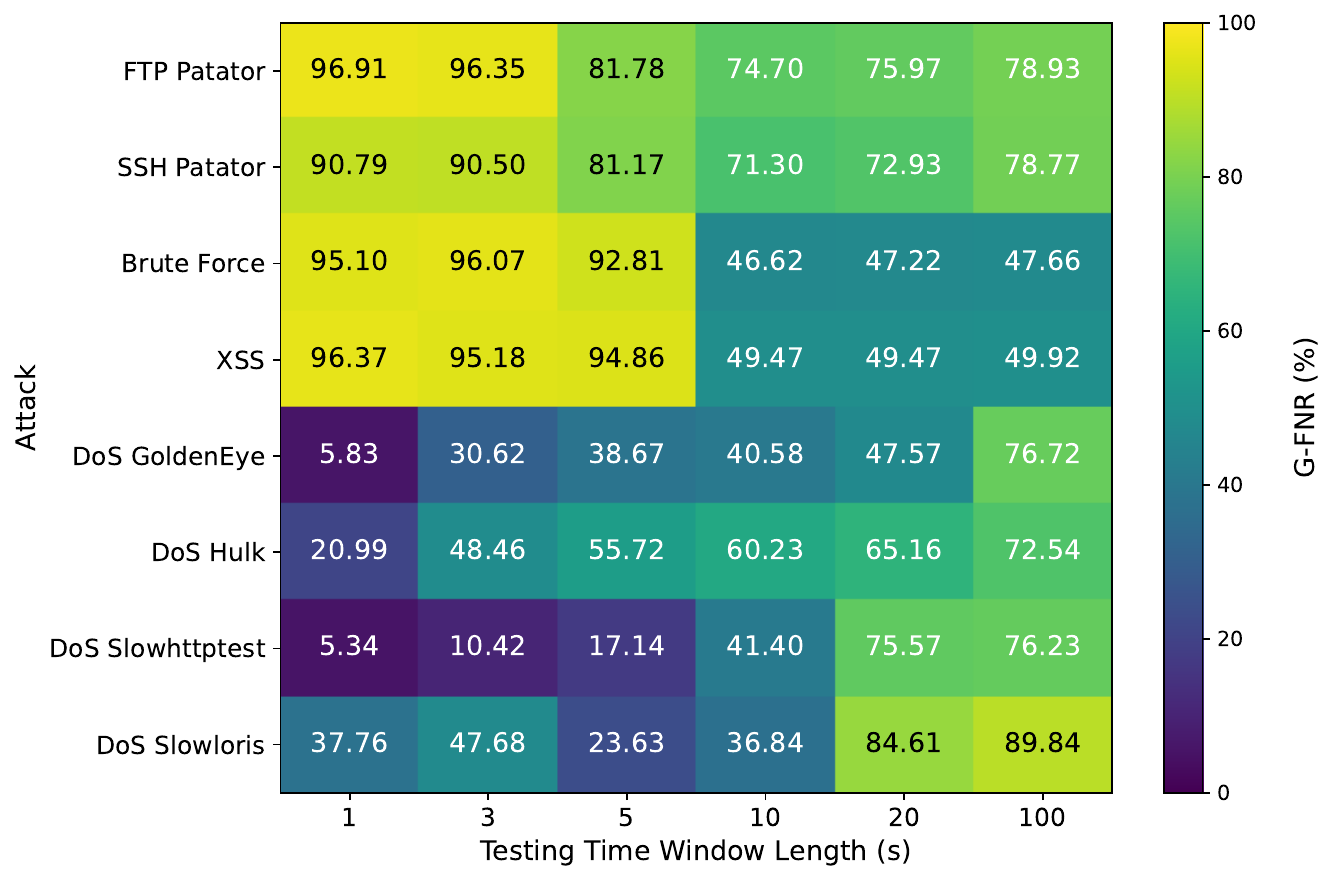}
        \subcaption{\ac{G-FNR} of LUCID trained with $t=10$s and evaluated using different testing time-window lengths.}
        \label{fig:lucid_t10_testing_windows}
    \end{minipage}
    \hfill
    \begin{minipage}[t]{0.49\textwidth}
        \centering
        \includegraphics[width=\linewidth]{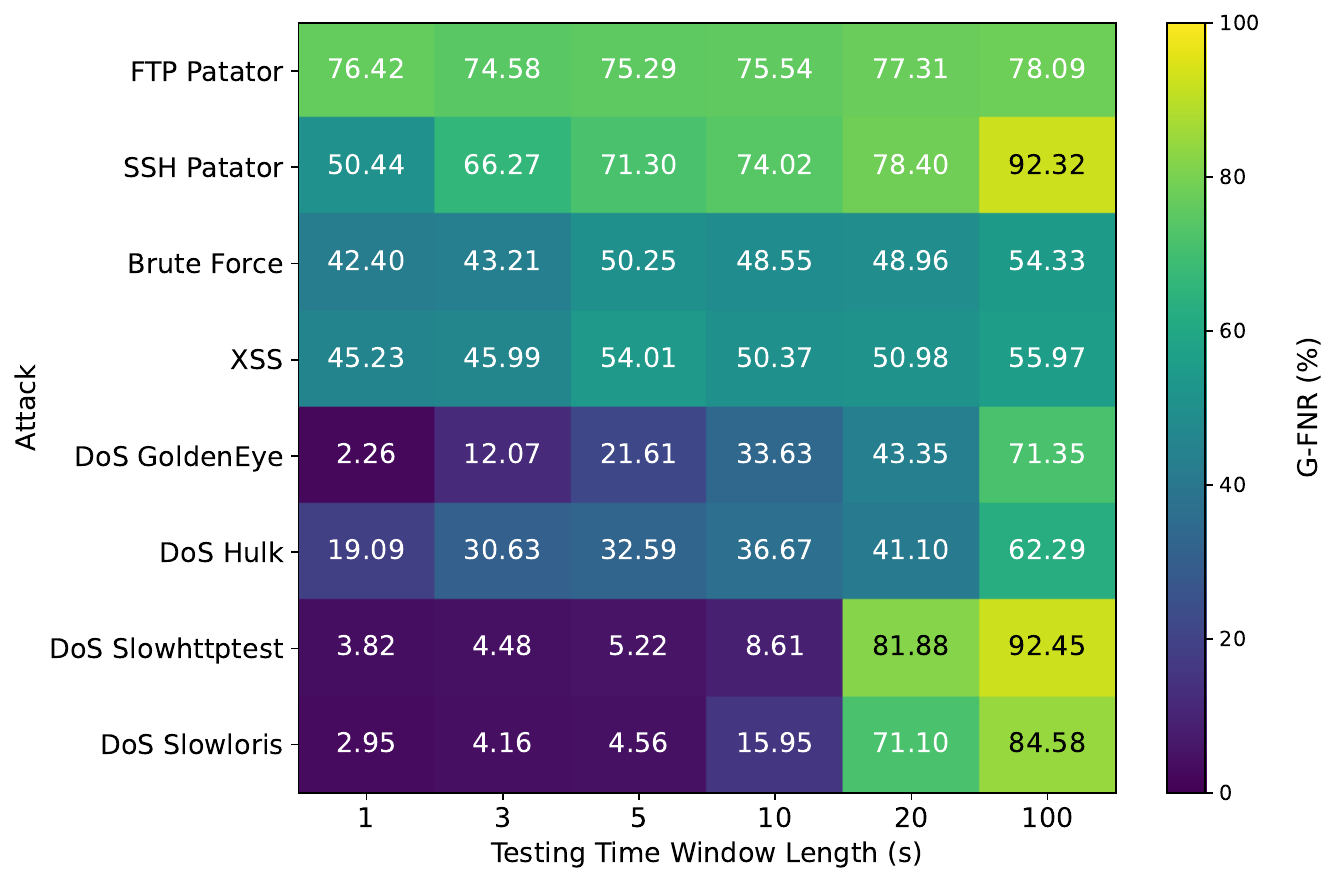}
        \subcaption{\ac{G-FNR} of LUCID trained and tested using multiple time-window lengths.}
        \label{fig:lucid_all_to_all}
    \end{minipage}
    \caption{\ac{G-FNR} under different training and testing time-window configurations after perturbation.}
    \label{fig:lucid_gfnr_comparison}
\end{figure*}

In this section, we evaluate the robustness of LUCID time windows-based \ac{ML}-\acp{NIDS} against realistic problem-space adversarial attacks. First, we investigate the robustness when using different detection time-window lengths, considering configuration in which the training and testing windows are either the same or different. Next, we analyze the detection of individual attack flows across successive detection windows to understand how continuous monitoring affects the ability to detect adversarial traffic. Finally, we assess the effectiveness of adversarial training in improving the robustness across different time-window lengths. The results show how the choice of detection window and the relationship between training and testing configurations significantly affect robustness, while adversarial training substantially improve robustness across all evaluated window lengths. 


\subsection{Time-window configurations}
\subsubsection{One-to-one} 
Table \ref{tab:lucid_gfnr} reports the \acsu{G-FNR} before and after adversarial perturbation for the six different detection time-window lengths. The results show that the detection window length has a significant impact on the robustness of the proposed time window-based \ac{ML}-\ac{NIDS}. While the detector achieves low \ac{G-FNR} before perturbation for all values of \(t\), adversarial traffic consistently degrades its performance, with the degradation becoming more pronounced as the time-window length increases.


This trend is consistent across almost all attack classes and is further confirmed by the average and weighted-average \ac{G-FNR}. The weighted-average \ac{G-FNR}, which accounts for class imbalance by weighting each attack class according to its prevalence, increases from \(18.17\%\) for \(t=1s\) to \(53.27\%\) for \(t=100s\), corresponding to a rise of more than 35 percentage points. The average \ac{G-FNR} shows a similar trend, increasing from \(18.99\%\) to \(52.57\%\). 

These results demonstrate that shorter detection windows substantially improve the detector’s resilience to adversarial traffic. This can be explained by the fact that shorter windows provide multiple detection opportunities while containing fewer packets and, consequently, fewer perturbed observations. As a result, the extracted feature vectors remain closer to those of the original malicious traffic, preserving the discriminative characteristics of the attack. In contrast, longer windows aggregate more perturbed packets, allowing the cumulative effects of delay, packet loss, corruption, and duplication to progressively alter the traffic statistics on which the detector relies.

\subsubsection{One-to-all} Figure \ref{fig:lucid_t10_testing_windows} presents the \ac{G-FNR} obtained by the LUCID model trained with a detection window of \(t=10s\) (selected as an intermediate value among the window lengths) and evaluated using different testing time-window lengths. The objective is to assess the robustness of the trained model when the temporal granularity used during inference differs from that used during training. This is a practical scenario in which the detection time-window length may be adjusted during deployment to adapt to changing network conditions or security requirements. The results reveal two distinct groups of attacks showing markedly different behaviors.

The first group, including \textit{FTP Patator}, \textit{SSH Patator}, \textit{Brute Force}, and \textit{XSS}, achieves its highest \ac{G-FNR} when tested with short time windows (\(t=1s\) and \(t=5s\)). The \ac{G-FNR} decreases when the testing window reaches the training value (\(t=10s\)) and then changes only slightly for larger time windows.
A different trend is observed for the second group, composed of \textit{DoS GoldenEye}, \textit{DoS Hulk}, \textit{DoS Slowhttptest}, and \textit{DoS Slowloris}. For these attacks, the lowest \ac{G-FNR} is generally obtained with testing windows shorter than or equal to the training window. When the testing window becomes larger than the training window, the \ac{G-FNR} increases significantly, showing that these attacks become easier to evade. 

It is worth noting that the two groups differ primarily in their average packet rate. 
For the first group, which shows a low average packet rate of \(10.5\) pps, short detection windows may contain too few packets to capture the characteristics needed to identify an attack, resulting in higher \ac{G-FNR}.
For window lengths of \(10\)s or longer, however, the \ac{G-FNR} remains stable, as the resulting flow representations are more consistent with those observed during training. In contrast, the high packet rate of the second group (\(366\) pps  on average) ensures that even short windows contain sufficient packets to characterize the attack, resulting in low \ac{G-FNR}. However, when the testing window is longer than the training window, the resulting flow representation increasingly differs from what the model learned during training, leading to an increase in \ac{G-FNR}.
    

\subsubsection{All-to-all} In this scenario, the model is exposed to a variety of time-window lengths during training, which may improve its ability to generalize across different testing configurations. The results show that training with multiple window lengths does not lead to consistent robustness across all testing window lengths (Figure \ref{fig:lucid_all_to_all}).
Compared to the \textit{one-to-all} configuration, training with multiple window lengths substantially reduces the \ac{G-FNR} for \textit{SSH Patator}, \textit{Brute Force}, and \textit{XSS} when shorter testing windows are used. 
However, the benefit becomes less pronounced for longer testing windows, particularly for the \ac{DoS} attacks. For \textit{DoS Slowhttptest} and \textit{DoS Slowloris}, the G-FNR remains low up to \(t=10s\) but increases sharply at \(t=20s\) and \(t=100s\).\\

The above results highlight three main findings: (i) better performance on training data does not necessarily translate into greater robustness against adversarial perturbations, suggesting that the choice of time-window length affects both learning and generalization to perturbed traffic; (ii) training and testing the \ac{ML}-\ac{NIDS} using the same window length generally yields greater robustness than using different lengths; and (iii) shorter detection windows generally provide better robustness, whereas longer windows tend to result in higher \ac{G-FNR} for several attacks.

\begin{table*}[t!]
\centering
\caption{LUCID $t=1$ FNR results per flow and per detection window after perturbation.}
\label{tab:lucid_t1_window}
\begin{adjustbox}{max width=\textwidth}
\renewcommand{\arraystretch}{1.0}
\begin{tabular}{l|ccc|ccc|ccc|ccc|ccc|c}
\toprule
\multirow{3}{*}{Attack} &
\multicolumn{15}{c|}{Detection Window number} &
\multirow{3}{*}{G-FNR} \\
\cmidrule(lr){2-16}
&
\multicolumn{3}{c|}{1} &
\multicolumn{3}{c|}{2} &
\multicolumn{3}{c|}{3} &
\multicolumn{3}{c|}{4} &
\multicolumn{3}{c|}{5} &
\\
\cmidrule(lr){2-4}
\cmidrule(lr){5-7}
\cmidrule(lr){8-10}
\cmidrule(lr){11-13}
\cmidrule(lr){14-16}
&
E\_F & A\_F & FNR &
E\_F & A\_F & FNR &
E\_F & A\_F & FNR &
E\_F & A\_F & FNR &
E\_F & A\_F & FNR &
\\
\midrule

FTP Patator
& 2783 & 3958 & \textbf{70.31\%}
& 225 & 820 & \textbf{27.44\%}
& 2 & 5 & \textbf{40.00\%}
& - & - & -
& - & - & -
& \textbf{56.48\%}
\\

SSH Patator
& 2160 & 2464 & \textbf{87.66\%}
& 255 & 1011 & \textbf{25.22\%}
& 0 & 12 & \textbf{0.00\%}
& - & - & -
& - & - & -
& \textbf{56.67\%}
\\

Brute Force
& 121 & 1349 & \textbf{8.97\%}
& 39 & 170 & \textbf{22.94\%}
& 1 & 1 & \textbf{100.00\%}
& - & - & -
& - & - & -
& \textbf{4.32\%}
\\

XSS
& 61 & 661 & \textbf{9.23\%}
& 31 & 58 & \textbf{53.45\%}
& - & - & -
& - & - & -
& - & - & -
& \textbf{4.67\%}
\\

DoS GoldenEye
& 4964 & 7574 & \textbf{65.54\%}
& 3657 & 7473 & \textbf{48.94\%}
& 1053 & 6899 & \textbf{15.26\%}
& 203 & 3694 & \textbf{5.50\%}
& 58 & 916 & \textbf{6.33\%}
& \textbf{1.73\%}
\\

DoS Hulk
& 6866 & 14072 & \textbf{48.79\%}
& 6638 & 13503 & \textbf{49.16\%}
& 4460 & 9303 & \textbf{47.94\%}
& 2294 & 4694 & \textbf{62.10\%}
& 982 & 2027 & \textbf{48.45\%}
& \textbf{19.40\%}
\\

DoS Slowhttptest
& 790 & 4213 & \textbf{18.75\%}
& 133 & 4006 & \textbf{3.32\%}
& 395 & 3763 & \textbf{10.50\%}
& 216 & 3487 & \textbf{6.19\%}
& 117 & 3233 & \textbf{3.62\%}
& \textbf{5.00\%}
\\

DoS slowloris
& 1563 & 3860 & \textbf{40.49\%}
& 1221 & 2477 & \textbf{49.29\%}
& 688 & 2009 & \textbf{34.25\%}
& 90 & 1880 & \textbf{2.44\%}
& 80 & 1254 & \textbf{6.38\%}
& \textbf{3.62\%}
\\

\bottomrule
\end{tabular}
\end{adjustbox}

\vspace{2mm}
\footnotesize
\textbf{E\_F} = Evading Flow \qquad
\textbf{A\_F} = Active Flow

\end{table*}

\begin{table*}[!t]
\centering
\caption{LUCID \ac{G-FNR} before and after adversarial training for various values of $t$.}
\label{tab:lucid_adv_training}
\begin{adjustbox}{max width=\textwidth}
\renewcommand{\arraystretch}{1.0}
\setlength{\tabcolsep}{2pt}
\begin{tabular}{lr|ccc|ccc|ccc|ccc|ccc|ccc}
\toprule
\multirow{3}{*}{Attack} &
\multirow{3}{*}{Number of Flow} &
\multicolumn{18}{c}{Detection windows length (second)}\\
\cmidrule(lr){3-20}
&
&
\multicolumn{3}{c|}{1} &
\multicolumn{3}{c|}{3} &
\multicolumn{3}{c|}{5} &
\multicolumn{3}{c|}{10} &
\multicolumn{3}{c|}{20} &
\multicolumn{3}{c}{100}\\
\cmidrule(lr){3-5}
\cmidrule(lr){6-8}
\cmidrule(lr){9-11}
\cmidrule(lr){12-14}
\cmidrule(lr){15-17}
\cmidrule(lr){18-20}
&
&
Before & After & Delta &
Before & After & Delta &
Before & After & Delta &
Before & After & Delta &
Before & After & Delta &
Before & After & Delta\\
\midrule

FTP Patator &
3958 &
56.48\% & 8.81\% & \textbf{-47.67\%} &
61.77\% & 4.07\% & \textbf{-57.70\%} &
73.75\% & 0.00\% & \textbf{-73.75\%} &
74.70\% & 0.33\% & \textbf{-74.37\%} &
75.19\%	& 0.10\% & \textbf{-75.09\%} &
76.20\% & 0.02\% & \textbf{-76.18\%} \\

SSH Patator &
2464 &
56.67\% & 8.06\% & \textbf{-48.61\%} &
63.60\% & 7.90\% & \textbf{-55.70\%} &
68.79\% & 0.00\% & \textbf{-68.79\%} &
71.30\% & 0.00\% & \textbf{-71.30\%} &
73.13\% & 0.09\% & \textbf{-73.04\%} &
74.39\% & 0.04\% & \textbf{-74.35\%} \\

Brute Force &
1349 &
4.32\% & 9.05\% & \textbf{+4.73\%} &
11.71\% & 4.24\% & \textbf{-7.47\%} &
47.74\% & 0.15\% & \textbf{-47.59\%} &
46.62\% & 0.22\% & \textbf{-46.40\%} &
47.46\% & 0.34\% & \textbf{-47.12\%} &
42.99\% & 0.67\% & \textbf{-42.32\%} \\

XSS &
661 &
4.67\% & 9.12\% & \textbf{+4.45\%} &
9.24\% & 4.38\% & \textbf{-4.86\%} &
50.07\% & 0.14\% & \textbf{-49.93\%} &
49.47\% & 0.15\% & \textbf{-49.32\%} &
50.53\% & 0.25\% & \textbf{-50.28\%} &
45.69\% & 0.45\% & \textbf{-45.24\%} \\

DoS GoldenEye &
7574 &
1.73\% & 0.98\% & \textbf{-0.75\%} &
18.20\% & 2.98\% & \textbf{-15.22\%} &
30.87\% & 2.60\% & \textbf{-28.27\%} &
40.58\% & 2.28\% & \textbf{-38.30\%} &
47.79\% & 1.50\% &	\textbf{-46.29\%} &
55.98\% & 0.25\% & \textbf{-55.73\%} \\

DoS Hulk &
14072 &
19.40\% & 0.14\% & \textbf{-19.26\%} &
37.00\% & 0.90\% & \textbf{-36.10\%} &
37.06\% & 0.00\% & \textbf{-37.06\%} &
60.23\% & 0.40\% & \textbf{-59.83\%} &
56.82\% & 0.38\% &	\textbf{-56.44\%} &
52.74\% & 0.32\% & \textbf{-52.42\%} \\

DoS Slowhttptest &
4213 &
5.00\% & 2.07\% & \textbf{-2.93\%} &
9.24\% & 2.92\% & \textbf{-6.32\%} &
15.43\% & 0.80\% & \textbf{-14.63\%} &
41.40\% & 1.23\% & \textbf{-40.17\%} &
38.10\% & 1.36\% &	\textbf{-36.74\%} &
36.98\% & 1.40\% & \textbf{-35.58\%} \\

DoS slowloris &
3860 &
3.62\% & 3.31\% & \textbf{-0.31\%} &
14.75\% & 8.47\% & \textbf{-6.28\%} &
19.30\% & 7.10\% & \textbf{-12.20\%} &
36.84\% & 1.19\% & \textbf{-35.65\%} &
34.22\% & 5.40\% &	\textbf{-28.82\%} &
35.57\% & 7.20\% & \textbf{-28.37\%} \\

\midrule

Average &
&
18.99\% & 5.19\% & \textbf{-13.79\%} &
28.19\% & 4.48\% & \textbf{-23.71\%} &
42.88\% & 1.35\% & \textbf{-41.53\%} &
52.64\% & 0.73\% & \textbf{-51.92\%} &
52.91\% & 1.18\% & \textbf{-51.73\%} &
52.57\% & 1.29\% & \textbf{-51.27\%} \\

Weighted average &
&
18.17\% & 2.72\% & \textbf{-15.45\%} &
30.86\% & 3.26\% & \textbf{-27.60\%} &
38.10\% & 1.33\% & \textbf{-36.77\%} &
53.43\% & 0.90\% & \textbf{-52.53\%} &
53.19\% & 1.17\% & \textbf{-52.03\%} &
53.27\% & 1.09\% & \textbf{-52.18\%} \\

\bottomrule
\end{tabular}
\end{adjustbox}
\end{table*}

\subsection{Successive detection windows}

In this analysis, we selected the LUCID model trained and tested with \(t=1s\), as it provided the best robustness in the previous experiments. We then analysed the detection performance of each attack flow independently across the successive detection windows in which it appears. Table \ref{tab:lucid_t1_window} reports the \ac{FNR} for each detection window, together with the \ac{G-FNR}, for the model trained with \(t=1s\). The columns \(A\_F\) and \(E\_F\) denote the number of active flows and the number of flows that evade detection in each consecutive detection window per flow, respectively. For example \(E\_F\) in \textit{Detection Window 1} column refers to the number of flows that evade detection in the first window where they have appeared. 

The results in Table \ref{tab:lucid_t1_window} show that most attacks experience their highest \ac{FNR} during the first detection window, where all malicious flows are initially active. However, many flows that evade detection in the first window are correctly identified in subsequent windows, leading to a substantially lower \ac{G-FNR} than the first-window \ac{FNR}. This behavior is particularly evident for \textit{FTP Patator} and \textit{SSH Patator}, whose first-window \ac{FNR} exceeds 70\%, while their \ac{G-FNR} is reduced to approximately 56\%. A similar trend is observed for \textit{DoS GoldenEye}, \textit{DoS Slowhttptest}, and \textit{DoS Slowloris}, where the \ac{FNR} decreases considerably in later detection windows. This show the benefit of continuous monitoring in time window-based \ac{NIDS}. Although a malicious flow may evade detection in one observation window, it remains subject to inspection in subsequent windows making evasion more challenging.


\subsection{Impact of adversarial training}

Table \ref{tab:lucid_adv_training} compares the \ac{G-FNR} before and after adversarial training for different detection time-window lengths. The results show that adversarial training greatly improves the robustness of the \ac{ML}-\ac{NIDS} for all evaluated window lengths. The improvement is particularly noticeable for longer windows, where the initial \ac{G-FNR} is higher and adversarial training leads to larger reductions.


After adversarial training, both average and weighted average \ac{G-FNR} remain below \(6\%\) for all evaluated window lengths, showing that adversarial training is an effective defense against the considered problem-space adversarial perturbations and greatly improves the robustness of the time window-based \ac{ML}-\acp{NIDS}.
\section{Conclusion}
\label{sec:concl}

In this paper, we evaluated the robustness of time-window-based \ac{ML}-\ac{NIDS} against realistic problem-space adversarial perturbations that preserve the functionality of malicious traffic. Through experiments on eight different network attacks, we showed that the detection time-window length significantly affects adversarial robustness. In general, shorter detection windows provide greater robustness, while static configurations, in which the model is trained and tested using the same window length, generally outperform dynamic configurations. Furthermore, adversarial training substantially improves robustness across all evaluated window lengths. These findings provide practical guidance for configuring online \ac{ML}-based \acp{NIDS}, particularly when balancing detection latency, accuracy, and robustness to adversarial attacks.

Future work will investigate whether these findings generalize across different \ac{NIDS} architectures and datasets and explore defense mechanisms to improve robustness in dynamic scenarios, where the detection window length may vary.

\section*{Acknowledgment}
 This work was supported by Ministero delle Imprese e del Made in Italy (IPCEI Cloud DM 27 giugno 2022 - IPCEI-CL-0000007) and European Union (Next Generation EU).
\section*{Declaration of Generative AI Use}
Generative AI tools were used to assist with language editing and improving the clarity and readability of the manuscript. The authors reviewed and validated the content and take full responsibility for the final version of the paper.

\balance
\bibliographystyle{IEEEtran}
\bibliography{biblio}

\end{document}